\documentclass[11pt]{article}
\pdfoutput=1
\usepackage[utf8]{inputenc}
\usepackage[english]{babel}
\usepackage{amsmath,amssymb}
\usepackage{graphicx}
\usepackage{xcolor}
\usepackage{cite}
\usepackage{caption}
\usepackage{booktabs}
\usepackage[bookmarks=true,linktocpage=true,colorlinks=true,allbordercolors=white,allcolors=blue]{hyperref}
\renewcommand{\arraystretch}{1.2}
\newcommand{\email}[1]{\href{mailto:#1}{#1}}
\newcommand{\gev}{\ensuremath{\,\mathrm{GeV}}}
\newcommand{\MPl}{M_{\rm Pl}}
\newcommand{\lam}{\lambda}
\newcommand{\lphi}{\lambda_\phi}
\newcommand{\lhphi}{\lambda_{H\phi}}
\newcommand{\ypsi}{y_\psi}
\newcommand{\RQ}{R_Q}
\begin{document}
\title{\LARGE {\bf Preferred axion window in \\ asymptotically safe quantum gravity}}
\author{\\ Kristjan M\"u\"ursepp$^{a,b}$\footnote{\email{kristjan.muursepp@kbfi.ee}}\,,
Daniele Rizzo$^{a}$\footnote{\email{daniele.rizzo@kbfi.ee}}\\[2ex]
\small {\em $^a$National Institute of Chemical Physics and Biophysics, R\"avala 10, 10143 Tallinn, Estonia}\\
\small {\em $^b$INFN, Laboratori Nazionali di Frascati, C.P.~13, 00044 Frascati, Italy}\\}
\date{}
\maketitle
\begin{abstract}
\noindent
We investigate how asymptotically safe quantum gravity
constrains the parameter space of phenomenologically preferred
hadronic axion models.
Adopting a heuristic multiplicative parametrization of
gravitational corrections to the matter $\beta$-functions,
we analyze the one-loop ultraviolet fixed points of the
gauge, Yukawa and scalar sectors for fifteen hadronic
axion models.
Requiring predictive Yukawa and scalar sectors, maximizing
predictivity in the gauge sector and matching to the measured
Standard Model couplings selects four heavy-quark
representations at one loop.
Of these, three admit solutions that persist upon
including the two-loop matter contributions.
For the surviving representations, the Peccei--Quinn-sector
couplings and particle masses are predicted as functions
of the axion decay constant, whose allowed range is itself
strongly constrained.
The preferred axion window in the axion mass--photon
coupling plane is consequently reduced to three finite
line segments, yielding both lower and upper bounds on
the axion mass.
The matching conditions also constrain the gravitational
contributions to the matter $\beta$-functions.
We discuss the cosmological implications of these
predictions in the post-inflationary scenario, in particular
those associated with heavy-quark decays and topological
defects.
Our results establish ultraviolet predictivity as an
additional selection criterion for hadronic axion models.
\end{abstract}

\newpage

\section{Introduction}

The absence of observable CP violation in strong interactions
remains one of the unresolved puzzles of the Standard Model
(SM).
In particular, the stringent upper bound on the neutron
electric dipole moment requires the effective quantum
chromodynamics (QCD) vacuum angle to satisfy
$|\bar{\theta}|\lesssim10^{-10}$.
The smallness of this parameter is neither explained by
the structure of the SM nor readily accounted for by the
anthropic principle~\cite{Dine:2018glh,DiLuzio:2020wdo}.
Going beyond the SM, the Peccei--Quinn (PQ)
mechanism~\cite{Peccei:1977hh,Peccei:1977ur} offers a
dynamical solution to this problem by introducing a global
chiral $U(1)_{\rm PQ}$ symmetry anomalous under QCD.
Its spontaneous breaking gives rise to a
pseudo-Nambu--Goldstone boson, the
axion~\cite{Weinberg:1977ma,Wilczek:1977pj}, whose potential,
generated by non-perturbative QCD effects, dynamically
relaxes the effective vacuum angle to zero.
Remarkably, the QCD axion also provides a well-motivated
dark matter (DM) candidate~\cite{Preskill:1982cy,Abbott:1982af,
Dine:1982ah}, thus simultaneously addressing two seemingly
unrelated shortcomings of the SM.

Although the relation between the axion mass $m_a$ and
its decay constant $f_a$ is fixed by
QCD~\cite{GrillidiCortona:2015jxo}, the phenomenology of
axion models is largely determined by the microscopic
realization of the PQ symmetry~\cite{DiLuzio:2020wdo}.
This is reflected not only in the couplings of the axion
to SM particles but also in the cosmological dynamics of
PQ symmetry breaking, which may give rise to observable
gravitational-wave signatures~\cite{DelleRose:2019pgi,
VonHarling:2019rgb,Chiang:2020aui,Ghoshal:2020vud,
Yang:2024npd,Benincasa:2026pmw,Bandyopadhyay:2026agz}.
Identifying theoretically consistent and phenomenologically
viable axion models is therefore of particular importance
for guiding experimental searches.

In hadronic axion models of the
Kim--Shifman--Vainshtein--Zakharov (KSVZ)
type~\cite{Kim:1979if,Shifman:1979if}, the mixed
$U(1)_{\rm PQ}\times SU(3)_c^2$ anomaly responsible
for generating the axion potential arises from the chiral
PQ charges of heavy vector-like quarks.
In the simplest realizations, a single heavy-quark
multiplet $Q$ transforming in a representation $\RQ$
of the SM gauge group is introduced.
Of particular relevance for experimental searches is the
axion-photon coupling $g_{a\gamma\gamma}$, whose model
dependence at leading order is encoded in the ratio $E/N$
of the electromagnetic and color anomaly coefficients.
The cosmological and theoretical viability of hadronic
axion models in the post-inflationary scenario was
systematically assessed in
Refs.~\cite{DiLuzio:2016sbl,DiLuzio:2017pfr} by requiring
that $Q$ decay sufficiently rapidly to avoid cosmologically
dangerous relics and that none of the SM gauge couplings
develop a Landau pole below $10^{18}$~GeV.
Adopting a benchmark heavy-quark mass of
$M_Q=5\times10^{11}$~GeV for the Landau-pole analysis,
these requirements singled out fifteen representations,
defining a phenomenologically preferred axion window
in the $(m_a,|g_{a\gamma\gamma}|)$ plane.\footnote{The
classification of preferred axion models has subsequently
been extended through a systematic analysis of models
containing multiple heavy quarks~\cite{Plakkot:2021xyx}
and by considering higher-dimensional heavy-quark decay
operators in cosmological scenarios involving early
matter domination~\cite{Cheek:2023fht,DiLuzio:2024xnt}.
In the present work, we restrict ourselves to the
original set of fifteen preferred representations,
each containing a single heavy-quark multiplet admitting
decay operators of dimension five or lower.}

While the absence of Landau poles below this reference
scale provides a criterion for the theoretical viability
of these models, it does not establish their consistency
at arbitrarily high energy scales.
Indeed, the choice of $10^{18}$~GeV in the original
classification was motivated by the expectation that
gravitational corrections to the gauge $\beta$-functions
remain negligible below this
scale~\cite{DiLuzio:2017pfr}.
In the present work, we investigate whether Landau poles
can be avoided altogether within the framework of
asymptotically safe quantum
gravity~\cite{Weinberg:1980gg,Reuter:1996cp}.
In this scenario, gravitational contributions to the matter
$\beta$-functions may induce ultraviolet (UV) fixed points,
providing a possible UV completion of the matter sector
while enhancing its predictivity~\cite{Eichhorn:2017ylw}.
In particular, the requirement that the renormalization-group
(RG) trajectories lie on the UV critical surface constrains
the couplings associated with irrelevant directions,
rendering their low-energy values predictions once the
relevant parameters are specified.

The present work builds upon our recent
study~\cite{Muursepp:2026esk} of asymptotic safety in
the minimal KSVZ model and its non-Abelian extension,
with particular emphasis on the pre-inflationary scenario.
If the PQ symmetry is broken before or during inflation
and is not subsequently restored, the cosmological
constraints associated with heavy colored relics can be
avoided, provided that their abundance after inflation
remains sufficiently suppressed.
Under these assumptions, the restrictions on the gauge
quantum numbers of the heavy quarks are considerably
relaxed.
This allowed us to consider the representation
$(\mathbf{3},\mathbf{1},q)$ with the hypercharge $q$
treated as a free parameter.

Here, we instead focus on the post-inflationary PQ
symmetry-breaking scenario, in which the requirement
of sufficiently rapid heavy-quark decays restricts
the set of cosmologically viable representations.
We extend our analysis to the fifteen preferred
hadronic axion models, allowing for non-minimal
representations under $SU(3)_c\times SU(2)_L$.
The hypercharge assignments are restricted by the
requirement that the heavy quark admit decay operators
of dimension five or lower.

For each of these models, we investigate the fixed-point
structure of the gauge, Yukawa and scalar sectors,
including, where allowed, additional renormalizable
Yukawa interactions between the heavy quark and SM
fermions.
We require all independent physical Yukawa and scalar
quartic directions to be irrelevant, while maximizing
the number of irrelevant directions in the gauge sector.
In the scalar sector, we select fixed points with a
negative Higgs quartic and a positive PQ quartic.
For a given particle content and PQ symmetry-breaking
scale, the RG trajectories are then determined by the
gravitational coefficients and the measured values of
the relevant gauge couplings.
The gravitational coefficients can in turn be constrained
by matching the remaining predicted couplings to their
measured low-energy values.
We thus investigate whether UV predictivity imposes
additional constraints on the viable heavy-quark
representations and the allowed ranges of the axion
mass and photon coupling.
Conversely, we examine how these matching conditions
constrain the gravitational contributions to the matter
$\beta$-functions.

The paper is organized as follows.
In Sec.~\ref{sec:models}, we introduce the heavy-quark
representations under consideration and classify the
distinct realizations of each model according to
the allowed PQ charge assignments.
In Sec.~\ref{sec:fp}, we describe the parametrization
of gravitational contributions to the matter
$\beta$-functions and analyze the one-loop fixed-point
structure of the gauge, Yukawa and scalar sectors.
In Sec.~\ref{sec:matching}, we numerically match the
resulting RG trajectories to the measured SM couplings,
assess the impact of two-loop matter contributions,
obtain predictions for the PQ-sector parameters and
discuss their implications for axion phenomenology.
Finally, we present our conclusions in
Sec.~\ref{sec:summary}.

\section{Hadronic axion models\label{sec:models}}

The hadronic axion models considered in this work are
obtained by extending the SM with a heavy vector-like
quark $Q=(Q_L,Q_R)$ and a complex scalar $\Phi$.
The fifteen models, denoted by $R_i$ ($i=1,\ldots,15$),
are distinguished by the representation of the heavy
quark under the SM gauge group
$SU(3)_c\times SU(2)_L\times U(1)_Y$,
\begin{equation}
    R_i=(R_{SU(3)_c},R_{SU(2)_L},q)_i,
\end{equation}
where $R_{SU(3)_c}$ and $R_{SU(2)_L}$ denote the
color and weak representations, respectively,
with dimensions
$d_{SU(3)_c}\equiv\dim(R_{SU(3)_c})$ and
$d_{SU(2)_L}\equiv\dim(R_{SU(2)_L})$,
while $q$ denotes the hypercharge.
The scalar $\Phi$ is a singlet under the SM gauge group
but transforms non-trivially under the global PQ symmetry.
Throughout this work, we adopt the GUT normalization
of the hypercharge coupling, $g_1=\sqrt{5/3}\,g_Y$.

Retaining only the dominant SM Yukawa coupling, $y_t$,
the renormalizable Yukawa interactions and the scalar
potential are given by
\begin{align}
    -\mathcal L_{\rm Yuk}
    &=
    y_t\,\bar q_L\widetilde H t_R
    +\sqrt{2}\,\ypsi\,\Phi\,\bar Q_L Q_R
    +\sum_m y_m\,\mathcal O_m
    +{\rm h.c.},
    \label{eq:yuk}\\
    V
    &=
    \lam_H(H^\dagger H)^2
    +\lphi|\Phi|^4
    +\lhphi H^\dagger H|\Phi|^2
    \nonumber\\
    &\quad
    -\mu_H^2H^\dagger H
    -\mu_\Phi^2|\Phi|^2.
\end{align}
The operators $\mathcal O_m$ describe the additional
renormalizable Yukawa interactions between the heavy
quark and SM fermions, whose existence and form depend
on both the gauge representation and the PQ charge
assignments of $Q$. These interactions are discussed
in Sec.~\ref{sec:PQcharges}.

Spontaneous breaking of the PQ symmetry occurs when
$\Phi$ develops a non-vanishing vacuum expectation value
$\langle\Phi\rangle=v_a/\sqrt{2}$.
In the broken phase, the PQ scalar can be parametrized as
\begin{equation}
    \Phi(x)=\frac{v_a+\rho(x)}{\sqrt{2}}\,
    e^{ia(x)/v_a},
\end{equation}
where $\rho$ and $a$ denote the radial mode and the
axion, respectively.
Neglecting the mixing between the heavy quark and SM
fermions, as well as that between the radial mode and
the SM Higgs boson, the corresponding tree-level masses
are given by
\begin{equation}
    M_Q=\ypsi v_a,\qquad
    m_\rho^2=2\lphi v_a^2.
\end{equation}
In this limit, the positivity of the radial-mode mass
squared requires $\lphi>0$ at the PQ symmetry breaking
scale.

Normalizing the PQ charge of $\Phi$ to unity, the
invariance of the heavy-quark Yukawa interaction
under the PQ symmetry requires $X_L-X_R=1$, where
$X_L$ and $X_R$ denote the PQ charges of $Q_L$ and
$Q_R$, respectively.
The color and electromagnetic anomaly coefficients
are then given by
\begin{align}
    N&=T(R_{SU(3)_c})\,d_{SU(2)_L},
    \nonumber\\
    E&=d_{SU(3)_c}\,d_{SU(2)_L}
    \left(q^2+\frac{d_{SU(2)_L}^2-1}{12}\right),
\end{align}
where $T(R_{SU(3)_c})$ denotes the Dynkin index of
the color representation, with
$T(\mathbf{3})=1/2$,
$T(\mathbf{6})=5/2$,
$T(\mathbf{8})=3$ and
$T(\mathbf{15})=10$.
The axion decay constant is defined as
\begin{equation}
    f_a\equiv\frac{v_a}{2N}
    =\frac{v_a}{N_{\rm DW}},
\end{equation}
where $N_{\rm DW}=2N$ is the domain-wall number.
As in the original classification of preferred axion
models~\cite{DiLuzio:2017pfr}, we do not impose
$N_{\rm DW}=1$ as an additional selection criterion.
For models with $N_{\rm DW}>1$, we assume that the
domain-wall problem can be resolved without significantly
modifying the RG evolution considered in this work. We will elaborate on possible solutions to the domain wall problem and the impact on the DM abundance in Sec.~\ref{sec:pheno}.

The axion mass and its coupling to photons are given
by~\cite{GrillidiCortona:2015jxo}
\begin{equation}
    m_a=5.70(7)~\mu{\rm eV}
    \left(\frac{10^{12}\gev}{f_a}\right),
    \qquad
    g_{a\gamma\gamma}=
    \frac{\alpha}{2\pi f_a}
    \left(\frac{E}{N}-1.92(4)\right).
    \label{eq:gagg}
\end{equation}
While the relation between the axion mass and its
decay constant is universal, the axion-photon coupling
depends on the heavy-quark representation through
the anomaly ratio $E/N$.

The fifteen heavy-quark representations considered
in this work are listed in Table~\ref{tab1:15models},
together with their anomaly ratios $E/N$, domain-wall
numbers $N_{\rm DW}$ and one-loop gauge $\beta$-function
coefficients $b_i$, defined through
\begin{equation}
    \beta_{g_i}^{(1)}=\frac{b_i}{16\pi^2}g_i^3.
\end{equation}
The signs of the coefficients $b_i$ determine which
gauge couplings are asymptotically free at one loop
in the absence of gravitational corrections.

\begin{table}[t]
    \centering
    \renewcommand{\arraystretch}{1.5}
    \setlength{\tabcolsep}{6pt}
    \begin{tabular}{@{}l|c|cc|cccc|cccc@{}}
        \toprule
        Model & $(d_{SU(3)_c},d_{SU(2)_L},q)$
        & $E/N$ & $N_{\rm DW}$
        & $b_1$ & $b_2$ & $b_3$ & non-AF
        & $a_\psi$ & $d_1$ & $d_2$ & $d_3$ \\
        \midrule

        $R_1$    & $(\mathbf{3},\mathbf{1},-\frac{1}{3})$
                 & $\frac{2}{3}$   & $1$
                 & $\frac{131}{30}$ & $-\frac{19}{6}$ & $-\frac{19}{3}$
                 & $g_1$
                 & $8$ & $\frac25$ & $0$ & $8$ \\

        $R_2$    & $(\mathbf{3},\mathbf{1},\frac{2}{3})$
                 & $\frac{8}{3}$   & $1$
                 & $\frac{31}{6}$   & $-\frac{19}{6}$ & $-\frac{19}{3}$
                 & $g_1$
                 & $8$ & $\frac85$ & $0$ & $8$ \\

        $R_3$    & $(\mathbf{3},\mathbf{2},\frac{1}{6})$
                 & $\frac{5}{3}$   & $2$
                 & $\frac{127}{30}$ & $-\frac{7}{6}$  & $-\frac{17}{3}$
                 & $g_1$
                 & $14$ & $\frac1{10}$ & $\frac92$ & $8$ \\

        $R_4$    & $(\mathbf{3},\mathbf{2},-\frac{5}{6})$
                 & $\frac{17}{3}$  & $2$
                 & $\frac{223}{30}$ & $-\frac{7}{6}$  & $-\frac{17}{3}$
                 & $g_1$
                 & $14$ & $\frac52$ & $\frac92$ & $8$ \\

        $R_5$    & $(\mathbf{3},\mathbf{2},\frac{7}{6})$
                 & $\frac{29}{3}$  & $2$
                 & $\frac{319}{30}$ & $-\frac{7}{6}$  & $-\frac{17}{3}$
                 & $g_1$
                 & $14$ & $\frac{49}{10}$ & $\frac92$ & $8$ \\

        $R_6$    & $(\mathbf{3},\mathbf{3},-\frac{1}{3})$
                 & $\frac{14}{3}$  & $3$
                 & $\frac{49}{10}$  & $\frac{29}{6}$ & $-5$
                 & $g_1,g_2$
                 & $20$ & $\frac25$ & $12$ & $8$ \\

        $R_7$    & $(\mathbf{3},\mathbf{3},\frac{2}{3})$
                 & $\frac{20}{3}$  & $3$
                 & $\frac{73}{10}$  & $\frac{29}{6}$ & $-5$
                 & $g_1,g_2$
                 & $20$ & $\frac85$ & $12$ & $8$ \\

        $R_8$    & $(\mathbf{3},\mathbf{3},-\frac{4}{3})$
                 & $\frac{44}{3}$  & $3$
                 & $\frac{169}{10}$ & $\frac{29}{6}$ & $-5$
                 & $g_1,g_2$
                 & $20$ & $\frac{32}{5}$ & $12$ & $8$ \\

        $R_9$    & $(\mathbf{6},\mathbf{1},-\frac{1}{3})$
                 & $\frac{4}{15}$  & $5$
                 & $\frac{139}{30}$ & $-\frac{19}{6}$ & $-\frac{11}{3}$
                 & $g_1$
                 & $14$ & $\frac25$ & $0$ & $20$ \\

        $R_{10}$ & $(\mathbf{6},\mathbf{1},\frac{2}{3})$
                 & $\frac{16}{15}$ & $5$
                 & $\frac{187}{30}$ & $-\frac{19}{6}$ & $-\frac{11}{3}$
                 & $g_1$
                 & $14$ & $\frac85$ & $0$ & $20$ \\

        $R_{11}$ & $(\mathbf{6},\mathbf{2},\frac{1}{6})$
                 & $\frac{2}{3}$   & $10$
                 & $\frac{131}{30}$ & $\frac56$ & $-\frac13$
                 & $g_1,g_2$
                 & $26$ & $\frac1{10}$ & $\frac92$ & $20$ \\

        $R_{12}$ & $(\mathbf{8},\mathbf{1},-1)$
                 & $\frac{8}{3}$   & $6$
                 & $\frac{21}{2}$   & $-\frac{19}{6}$ & $-3$
                 & $g_1$
                 & $18$ & $\frac{18}{5}$ & $0$ & $18$ \\

        $R_{13}$ & $(\mathbf{8},\mathbf{2},-\frac{1}{2})$
                 & $\frac{4}{3}$   & $12$
                 & $\frac{73}{10}$  & $\frac{13}{6}$ & $1$
                 & $g_1,g_2,g_3$
                 & $34$ & $\frac9{10}$ & $\frac92$ & $18$ \\

        $R_{14}$ & $(\mathbf{15},\mathbf{1},-\frac{1}{3})$
                 & $\frac16$       & $20$
                 & $\frac{163}{30}$ & $-\frac{19}{6}$ & $\frac{19}{3}$
                 & $g_1,g_3$
                 & $32$ & $\frac25$ & $0$ & $32$ \\

        $R_{15}$ & $(\mathbf{15},\mathbf{1},\frac{2}{3})$
                 & $\frac23$       & $20$
                 & $\frac{283}{30}$ & $-\frac{19}{6}$ & $\frac{19}{3}$
                 & $g_1,g_3$
                 & $32$ & $\frac85$ & $0$ & $32$ \\

        \bottomrule
    \end{tabular}
    \caption{The fifteen preferred hadronic axion models
    of Ref.~\cite{DiLuzio:2017pfr}, together with their
    electromagnetic-to-color anomaly ratios $E/N$,
    domain-wall numbers $N_{\rm DW}$, one-loop gauge
    $\beta$-function coefficients $b_i$ above the heavy-quark
    mass threshold $M_Q$, and the Yukawa $\beta$-function
    coefficients $a_\psi$ and $d_i$ defined in
    Eq.~\eqref{eq:yuk_coefficients}.
    The gauge couplings that are not asymptotically free (AF)
    at one loop in the absence of gravitational corrections
    are listed in the column labeled non-AF.}
    \label{tab1:15models}
\end{table}

\subsection{PQ charge assignments and heavy-light quark mixing\label{sec:PQcharges}}

Although the condition $X_L-X_R=1$ fixes the difference
between the PQ charges of the heavy-quark chiral
components, their individual values are not uniquely
determined. Different PQ charge assignments can therefore
give rise to distinct realizations of a given model,
with identical gauge quantum numbers and anomaly
coefficients but different sets of allowed renormalizable
interactions.

For the representations $R_1$--$R_7$, gauge-invariant
operators of dimension four or lower coupling the heavy
quark to SM fermions can be constructed. Depending on
the PQ charge assignments, these interactions may take
the form of Yukawa couplings involving either the SM
Higgs doublet $H$ or the PQ scalar $\Phi$, or dimension-three
fermion mass-mixing terms. The latter do not contribute
to the $\beta$-functions of the dimensionless couplings
in a mass-independent renormalization scheme and are
not included in our fixed-point analysis.

The PQ charge assignments admitting additional
renormalizable Yukawa interactions, together with the
corresponding operators $\mathcal O_m$ entering
Eq.~\eqref{eq:yuk}, are listed in
Table~\ref{tab:PQcharges}.
We assume that the heavy quark couples to a single
generation of SM fermions at a time and distinguish
between interactions involving the first and third
generations. The second-generation case is not considered
separately, since its RG evolution coincides with that
of the first-generation case in the approximation in
which all SM Yukawa couplings except $y_t$ are neglected.

With these assumptions, we identify twenty distinct
realizations of the models $R_1$--$R_7$, which we
distinguish by appending capital letters to the model
label $R_{iX}$, with $i=1$--$7$ and $X=A$--$D$ for $i=1,2,3$, while $X=A,B$ only for $i=4,\dots,7$.

The labels $A,B$ correspond to scenarios, where only the left- or right-handed heavy quark is charged under PQ symmetry, while realizations $C,D$ correspond to the case where both chiralities are charged under PQ. The scenario $X = A,C$ describes the mixing of the heavy quark with the third generation SM fermions, while $B,D$ correspond to the mixing with the first generation SM fermions.

For the remaining representations, $R_8$--$R_{15}$,
heavy-quark decays require operators of dimension
greater than four. Since these operators are not included
in the present RG analysis, no additional renormalizable
Yukawa interactions between the heavy quark and SM
fermions arise. Consequently, each of these representations
corresponds to a single realization within the considered
truncation.

Although the additional Yukawa couplings $y_m$ may be
small if their sole phenomenological purpose is to
ensure sufficiently rapid heavy-quark decays, their
values are not fixed a priori.
In particular, the fixed-point structure of the Yukawa
sector may admit solutions with non-vanishing values
of these couplings. We therefore retain all the Yukawa
interactions listed in Table~\ref{tab:PQcharges} in the
subsequent fixed-point analysis, with the exception of the
realizations $R_{2A}$ and $R_{3A}$, which are discarded
in Sec.~\ref{sec:yukfp}.

\begin{table}[t]
    \centering
    \renewcommand{\arraystretch}{1.4}
    \setlength{\tabcolsep}{6pt}
    \begin{tabular}{@{}lclc@{}}
        \toprule
        Model
        & $(X_L,X_R)$
        & Additional Yukawa operators $\mathcal O_m$
        & SM generation \\
        \midrule

        $R_{1\mathrm{A(B)}}$ & $(1,0)$
        & $\bar Q_L d_R\Phi,\quad \bar q_L Q_R H$
        & 3(1) \\

        $R_{1\mathrm{C(D)}}$ & $(-1,-2)$
        & $\bar Q_L d_R\Phi^\dagger$
        & 3(1) \\

        \midrule

        $R_{2\mathrm{A(B)}}$ & $(1,0)$
        & $\bar Q_L u_R\Phi,\quad
           \bar q_L Q_R\widetilde H$
        & 3(1) \\

        $R_{2\mathrm{C(D)}}$ & $(-1,-2)$
        & $\bar Q_L u_R\Phi^\dagger$
        & 3(1) \\

        \midrule

        $R_{3\mathrm{A(B)}}$ & $(0,-1)$
        & $\bar Q_L d_R H,\quad
           \bar Q_L u_R\widetilde H,\quad
           \bar q_L Q_R\Phi$
        & 3(1) \\

        $R_{3\mathrm{C(D)}}$ & $(2,1)$
        & $\bar q_L Q_R\Phi^\dagger$
        & 3(1) \\

        \midrule

        $R_{4\mathrm{A(B)}}$ & $(0,-1)$
        & $\bar Q_L d_R\widetilde H$
        & 3(1) \\

        \midrule

        $R_{5\mathrm{A(B)}}$ & $(0,-1)$
        & $\bar Q_L u_R H$
        & 3(1) \\

        \midrule

        $R_{6\mathrm{A(B)}}$ & $(1,0)$
        & $\bar q_L Q_R H$
        & 3(1) \\

        \midrule

        $R_{7\mathrm{A(B)}}$ & $(1,0)$
        & $\bar q_L Q_R\widetilde H$
        & 3(1) \\

        \bottomrule
    \end{tabular}
    \caption{Distinct realizations of the hadronic axion
    models $R_1$--$R_7$, classified according to the PQ
    charge assignments $(X_L,X_R)$ and the generation
    of SM fermions coupled to the heavy quark. The representations A, C include the coupling of the third generation SM quarks to the heavy fields, while the representations B,D couple the first generations.
    The corresponding additional renormalizable Yukawa
    operators entering Eq.~\eqref{eq:yuk} are listed
    in the third column.
    Gauge and Lorentz contractions are understood.}
    \label{tab:PQcharges}
\end{table}

\section{One-loop fixed points in asymptotically safe gravity\label{sec:fp}}

Asymptotic safety proposes that quantum gravity is UV complete thanks to an interacting fixed point of the RG flow~\cite{Weinberg:1980gg,Reuter:1996cp}. Gravity then also modifies the running of the matter couplings above the Planck scale, and can render them asymptotically safe or even asymptotically free. The interested reader is referred to Ref.~\cite{Eichhorn:2018yfc} for a review of asymptotically safe gravity and its implications for particle physics.

Since the full gravity--matter RG flow is not known, we adopt the heuristic approach of Ref.~\cite{Muursepp:2026esk} and of Refs.~\cite{Eichhorn:2017ylw,Eichhorn:2018whv,Reichert:2019car,Alkofer:2020vtb,Kowalska:2020gie,Kowalska:2020zve,Kowalska:2022ypk,Chikkaballi:2022urc,Kotlarski:2023mmr,Chikkaballi:2023cce,Chikkaballi:2025pnw}, in which gravity enters through a single term in each $\beta$-function. Above the Planck scale $\MPl=2.435\times10^{18}$~GeV,
\begin{equation}
 \beta_{g_i}=\beta_{g_i}^{\rm matter}-f_g\,g_i,\qquad \beta_{y_i}=\beta_{y_i}^{\rm matter}-f_y\,y_i,\qquad \beta_{\lam_i}=\beta_{\lam_i}^{\rm matter}-f_\lam\,\lam_i\qquad(\mu>\MPl),
\end{equation}
where $\beta_X=dX/d\ln\mu$ and the same $f_g$, $f_y$, $f_\lambda$ are used for all particles of the same spin. Gravitational corrections are switched off sharply below $\MPl$. In Ref.~\cite{Kotlarski:2023mmr} this assumption was relaxed in gauge--Yukawa systems by allowing for scale-dependent $f_g$ and $f_y$, i.e.\ a smooth decoupling: the predictions for the irrelevant gauge couplings change by less than $1\%$, and those for the Yukawa couplings only moderately, unless they arise from a fine-tuned cancellation. Functional RG studies indicate $f_g\geq0$~\cite{Folkerts:2011jz}, while the sign and size of $f_y$ and $f_\lam$ are not settled~\cite{Eichhorn:2016esv,Pastor-Gutierrez:2022nki,deBrito:2025nog,Wetterich:2016uxm,Eichhorn:2017als,Pawlowski:2018ixd,Eichhorn:2020kca,Giacometti:2026zrs}. We therefore treat $f_g,f_y,f_\lam$ as free constants, to be fixed by the measured SM couplings.

The UV behavior is controlled by the fixed points of these $\beta$-functions, at which all couplings stop running. Close to a fixed point $g^*$, the couplings evolve as $g_i(\mu)=g_i^*+\sum_Ic_IV_I^{\,i}(\mu/\MPl)^{-\theta_I}$, where the critical exponents $\theta_I=-{\rm eig}\,(\partial\beta_i/\partial g_j)|_{g^*}$ classify the directions as relevant ($\theta_I>0$) or irrelevant ($\theta_I<0$). The coefficient $c_I$ of a relevant direction is a free parameter, fixed by experiment. An irrelevant direction reaches the fixed point only for $c_I=0$, so the corresponding low-energy coupling is a \emph{prediction}. We are therefore interested in fixed points at which all matter couplings are irrelevant, except for the non-Abelian gauge couplings. These are asymptotically free and always relevant ($\theta=f_g$), so that they are fixed by their measured values.

Throughout, we express the RG evolution in terms of $t\equiv\ln(\mu/\mu_0)/16\pi^2$, with dots denoting $d/dt$, so that for a generic coupling $X$
\begin{equation}
    \dot X
    =16\pi^2\beta_X^{\rm matter}
    -16\pi^2 f_X X\,\Theta(\mu-\MPl),
\end{equation}
with $f_X=f_g,f_y,f_\lambda$ for gauge, Yukawa and scalar quartic couplings, respectively. At one loop the stability matrix is block triangular, so the fixed points can be determined sequentially in the gauge, Yukawa and scalar sectors, which we do analytically in the following subsections. The scalar sector was discussed in detail in Secs.~3.4--3.6 of Ref.~\cite{Muursepp:2026esk}, and we focus here on the features that depend on the heavy-quark representation.

\subsection{Gauge sector\label{sec:gaugefp}}

At one loop, the RG evolution of the gauge couplings
is governed by
\begin{equation}
    \dot g_i=b_i g_i^3
    -16\pi^2 f_g g_i\,\Theta(\mu-\MPl).
\end{equation}
Below $M_Q$, the
coefficients take their SM values,
$(b_1^{\rm SM},b_2^{\rm SM},b_3^{\rm SM})
=(\frac{41}{10},-\frac{19}{6},-7)$.
Above the heavy quark threshold, the coefficients $b_i$ receive
additional contributions that depend on the
representation of the heavy quark under the SM
gauge group, given by
\begin{align}
 \nonumber b_1&=b_1^{\rm SM}+\frac45 q^2 d_{SU(2)_L} d_{SU(3)_c},\\ b_2&= b_2^{\rm SM}+\frac43T(R_{SU(2)_L})\,d_{SU(3)_c},\\ \nonumber b_3&=b_3^{\rm SM} +\frac43T(R_{SU(3)_c})\,d_{SU(2)_L}.
\end{align}
The values of $b_i$ for each representation are
listed in Table~\ref{tab1:15models}.

As can be seen from Table~\ref{tab1:15models},
both non-Abelian gauge couplings retain their
asymptotically free behavior in the absence of
gravitational corrections in models $R_1$--$R_5$,
$R_9$, $R_{10}$ and $R_{12}$.

In contrast, the additional heavy-quark contribution
renders $b_2>0$ in models $R_6$--$R_8$, $R_{11}$
and $R_{13}$, and $b_3>0$ in models $R_{13}$--$R_{15}$.
The coefficient $b_1$ remains positive in all fifteen
models. In the absence of gravitational corrections,
the corresponding gauge couplings would therefore
develop Landau poles at sufficiently high energies.

While the asymptotically free couplings only exhibit a Gaussian fixed point, with $\theta=f_g>0$, the couplings with $b_i>0$ also possess an interacting fixed point~\cite{Eichhorn:2017lry,Eichhorn:2017ylw},
\begin{equation}\label{eq:gfp}
 g_i^{*2}=\frac{16 \pi^2 f_g}{b_i},\qquad\theta_{g_i}=-2f_g,
\end{equation}
which corresponds to an irrelevant direction. In each model, we select the gauge fixed point with
the maximum number of irrelevant directions.
Thus, all gauge couplings with $b_i>0$ are required
to approach their interacting fixed points, whereas
those with $b_i<0$ approach their Gaussian fixed
points and correspond to relevant directions. Since the interacting gauge fixed points correspond
to irrelevant directions, the corresponding gauge
couplings remain constant above the Planck scale
at one loop. Matching to their RG evolution below
$\MPl$ then imposes
\begin{equation}\label{eq:gcond}
    f_g=\frac{b_i}{16\pi^2}g_i^2(\MPl),
    \qquad
    \frac{1}{g_i^2(\MPl)}
    =
    \frac{1}{g_i^2(m_t)}
    -\frac{b_i^{\rm SM}}{8\pi^2}
    \ln\frac{M_Q}{m_t}
    -\frac{b_i}{8\pi^2}
    \ln\frac{\MPl}{M_Q}.
\end{equation}

With a single gauge coupling at its interacting fixed
point, the matching condition determines $f_g$ as a
function of $M_Q$, leaving the latter as a free parameter.
If two gauge couplings are required to approach their
interacting fixed points, the two matching conditions
can instead determine both $f_g$ and $M_Q$.

Eliminating $f_g$ from the two matching conditions,
the logarithms involving $\MPl$ cancel, yielding
\begin{equation}\label{eq:fa}
    \ln\frac{M_Q}{m_t}
    =
    8\pi^2
    \frac{
        \dfrac{1}{b_i g_i^2(m_t)}
        -\dfrac{1}{b_j g_j^2(m_t)}
    }{
        \dfrac{b_i^{\rm SM}}{b_i}
        -\dfrac{b_j^{\rm SM}}{b_j}
    }.
\end{equation}
Thus, provided that a consistent solution exists,
the heavy-quark mass is determined entirely by the
measured values of the gauge couplings at $m_t$ and
the one-loop $\beta$-function coefficients.

The models for which more than one gauge $\beta$-function
coefficient is positive are summarized in
Table~\ref{tab:multi_nonAF}.
In models $R_6$--$R_8$, the heavy quark transforms
in the adjoint representation of $SU(2)_L$,
whose contribution to $b_2$ exceeds the negative
SM contribution. A similar effect occurs in models
$R_{11}$ and $R_{13}$, where the heavy quarks
transform as weak doublets but possess larger
color multiplicities.

In models $R_{14}$ and $R_{15}$, the large Dynkin
index of the $\mathbf{15}$ representation of
$SU(3)_c$ results in a positive contribution to
$b_3$ exceeding the negative SM contribution.

In model $R_{13}$, all three gauge $\beta$-function
coefficients are positive. Requiring all three
gauge couplings to approach their interacting
fixed points leads to three matching conditions
for the two unknowns $M_Q$ and $f_g$.
We find that these conditions cannot be satisfied
simultaneously.
\begin{table}[t]
    \centering
    \renewcommand{\arraystretch}{1.15}
    \begin{tabular}{lccc}
        \toprule
        model & non-AF couplings & $M_Q$ [GeV] & $f_g$ \\
        \midrule
        $R_6$    & $g_1,g_2$     & $10^{12.81}$ & 0.0119 \\
        $R_7$    & $g_1,g_2$     & $10^{6.37}$  & 0.0286 \\
        $R_8$    & $g_1,g_2$     & ---          & ---    \\
        $R_{11}$ & $g_1,g_2$     & ---          & ---    \\
        $R_{13}$ & $g_1,g_2,g_3$ & over-constrained & --- \\
        $R_{14}$ & $g_1,g_3$     & $10^{15.94}$ & 0.0130 \\
        $R_{15}$ & $g_1,g_3$     & $10^{10.67}$ & 0.0388 \\
        \bottomrule
    \end{tabular}
\caption{One-loop gauge-sector matching for the
models with more than one positive gauge $\beta$-function
coefficient $b_i$. The heavy-quark mass threshold
$M_Q$ and the gravitational coefficient $f_g$
are determined from Eqs.~\eqref{eq:gcond}
and~\eqref{eq:fa}.
A dash indicates the absence of a consistent
solution satisfying $m_t<M_Q<\MPl$ and $f_g>0$.}
    \label{tab:multi_nonAF}
\end{table}

\subsection{Yukawa sector\label{sec:yukfp}}

We now proceed to the analysis of the fixed points of the Yukawa sector.
In addition to the top-quark Yukawa $y_t$
and the heavy-quark Yukawa $y_\psi$,
the models $R_1$--$R_7$ contain additional
Yukawa couplings $y_m$, depending on the gauge
representation and PQ charge assignment of the
heavy quark, as discussed in
Sec.~\ref{sec:PQcharges}.

With the exception of the realizations $R_{2A}$ and
$R_{3A}$, the one-loop RG equations for the Yukawa
couplings above the Planck scale take the form
\begin{equation}\label{eq:yuk_beta}
    \dot y_a =
    y_a\left(
        \sum_b M_{ab}y_b^2
        -\sum_iU_{ai}g_i^2
        -16\pi^2 f_y
    \right),
\end{equation}
where the indices $a,b\in\{t,\psi,m_1,\ldots,m_{n_m}\}$
run over all Yukawa couplings present in a given
realization, with $n_m$ denoting the number of
additional Yukawa interactions listed in
Table~\ref{tab:PQcharges}.
The indices $i=1,2,3$ label the SM gauge groups.
The matrices $M$ and $U$ encode the coefficients
of the Yukawa and gauge contributions, respectively,
and depend on the gauge representation and PQ charge
assignment of the heavy quark.

In the realizations $R_{2A}$ and $R_{3A}$, a SM fermion and
the heavy quark carry identical gauge and PQ charges:
$t_R$ and $Q_R$ in $R_{2A}$, and $q_L$ and $Q_L$ in $R_{3A}$
(for $y_{m_1}=0$).
The Yukawa couplings mixing them can then be rotated into each other,
and the Yukawa $\beta$-functions acquire terms cubic in the
couplings, for instance
$\beta_{y_t}\supset y_\psi y_{m_1}y_{m_2}/\sqrt2$ in $R_{2A}$.
The couplings are therefore not multiplicatively renormalized:
once one coupling of such a cycle is non-zero, the others cannot vanish,
and Eq.~\eqref{eq:yuk_beta} does not apply.
We do not consider these two realizations further.\footnote{We have checked numerically that this does not affect
our conclusions: in $R_{2A}$ the only predictive point has vanishing
mixing couplings and coincides with that of the other $R_2$ realizations, which cannot be
matched to the SM, while in $R_{3A}$ no predictive point has a viable
scalar sector.}

The multiplicative structure of
Eq.~\eqref{eq:yuk_beta} allows for fixed points
with different combinations of vanishing and
non-vanishing Yukawa couplings.
We denote by $S$ the set of indices for the Yukawa couplings
that are non-zero at a given fixed point.

For each choice of $S$, the fixed-point conditions
for the non-vanishing Yukawa couplings are given by
\begin{equation}
    \sum_{b\in S}M_{ab}y_b^{*2}
    =
    16\pi^2f_y+\sum_i U_{ai}g_i^{*2},
    \qquad a\in S.
\end{equation}
We denote by $M_S=(M_{ab})\big \rvert_{a,b\in S}$ the
submatrix of $M$ associated with the non-vanishing
Yukawa couplings.
Provided that $M_S$
is invertible, the fixed-point values are obtained
from
\begin{equation}\label{eq:US}
    y_a^{*2}
    =
    \sum_{b\in S}(M_S^{-1})_{ab}
    \left(
        16\pi^2f_y
        +\sum_i U_{bi}g_i^{*2}
    \right),
    \qquad a\in S.
\end{equation}
A physical solution then requires $y_a^{*2}>0$ for
all $a\in S$.

The predictivity of a given fixed point is
determined by the corresponding critical exponents.
For the non-vanishing Yukawa couplings, the
elements of the Yukawa stability submatrix are
given by
\begin{equation}
    B_{ab}^{(y)}
    \equiv
    \frac{1}{16\pi^2}
    \left.
    \frac{\partial\dot y_a}{\partial y_b}
    \right|_*
    =
    \frac{2M_{ab}y_a^*y_b^*}{16\pi^2},
    \qquad a,b\in S.
\end{equation}
The corresponding critical exponents are
obtained as the eigenvalues of $-B^{(y)}$.

For the Yukawa couplings that vanish at the fixed
point, the multiplicative structure of
Eq.~\eqref{eq:yuk_beta} ensures that the corresponding
off-diagonal elements of the Yukawa stability matrix
vanish. Their critical exponents are therefore given by
\begin{equation}\label{eq:thetaa}
    \theta_a
    =
    f_y+\frac{1}{16\pi^2}
    \left(
        \sum_i U_{ai}g_i^{*2}
        -\sum_{b\in S}M_{ab}y_b^{*2}
    \right),
    \qquad a\notin S.
\end{equation}

We begin by investigating the fixed points for which
both the top-quark and heavy-quark Yukawa couplings
are non-zero, while all additional Yukawa couplings
vanish, corresponding to $S=\{t,\psi\}$.
In this case, the relevant submatrices of $M$ and $U$
take the form
\begin{equation}
    M_S=
    \begin{pmatrix}
        \frac92 & 0\\
        0 & a_\psi
    \end{pmatrix},
    \qquad
    U_S=
    \begin{pmatrix}
        \frac{17}{20} & \frac94 & 8\\
        d_1 & d_2 & d_3
    \end{pmatrix}.
\end{equation}
The representation-dependent coefficients are given by
\begin{align}
    a_\psi&=2(1+d_{SU(3)_c}d_{SU(2)_L})
    \nonumber\\
    d_1&=\frac{18}{5}q^2,
    \qquad
    d_2=6C_2(R_{SU(2)_L}),
    \qquad
    d_3=6C_2(R_{SU(3)_c}),
    \label{eq:yuk_coefficients}
\end{align}
where $C_2(R)$ denotes the quadratic Casimir of
the corresponding gauge representation.
The values of these coefficients for the fifteen
models are listed in Table~\ref{tab1:15models}.

Using the gauge fixed-point values of
Eq.~\eqref{eq:gfp}, we define
\begin{equation}
    \kappa_t=
    \sum_{i\in G}\frac{U_{ti}}{b_i},
    \qquad
    \kappa_\psi=
    \sum_{i\in G}\frac{d_i}{b_i},
\end{equation}
where $G$ denotes the set of indices associated
with interacting gauge fixed points.
The fixed-point values of the Yukawa couplings
are then obtained from Eq.~\eqref{eq:US} as
\begin{equation}\label{eq:yfp}
    y_t^{*2}
    =
    \frac{32\pi^2}{9}
    \left(f_y+\kappa_t f_g\right),
    \qquad
    y_\psi^{*2}
    =
    \frac{16\pi^2}{a_\psi}
    \left(f_y+\kappa_\psi f_g\right).
\end{equation}
The corresponding critical exponents are
\begin{equation}
    \theta_{y_t}
    =
    -\frac{9y_t^{*2}}{16\pi^2},
    \qquad
    \theta_{y_\psi}
    =
    -\frac{2a_\psi y_\psi^{*2}}{16\pi^2}.
\end{equation}
Both directions are therefore irrelevant whenever
the interacting Yukawa fixed point exists, which
requires
\begin{equation}\label{eq:yuk_existence}
    \frac{f_y}{f_g}>
    -\min(\kappa_t,\kappa_\psi).
\end{equation}
For a given representation, the existence and
relevance properties of the Yukawa fixed points
are thus determined by the ratio $f_y/f_g$,
while $f_g$ determines the overall magnitude
of the squared fixed-point couplings.

For the representations $R_8$--$R_{15}$,
no additional renormalizable Yukawa interactions
between the heavy quark and SM fermions arise, i.e.\ $S = \{t,\psi\}$.
The fixed point given in Eq.~\eqref{eq:yfp}
is therefore predictive in the Yukawa sector
whenever the condition in
Eq.~\eqref{eq:yuk_existence} is satisfied.

For the representations $R_1$--$R_7$, the
additional Yukawa interactions enlarge the
space of possible fixed points.
We therefore investigate all allowed combinations
of vanishing and non-vanishing Yukawa couplings,
retaining only the fixed points at which both
$y_t$ and $y_\psi$ are non-zero and all independent
physical Yukawa directions are irrelevant.

In particular, for $S=\{t,\psi\}$, where only $y_t^\ast$ and $y_\psi^\ast$ are non-zero,
full predictivity still requires the
irrelevance of the directions associated with
the vanishing mixing couplings.
For the multiplicatively renormalized realizations,
substituting Eqs.~\eqref{eq:gfp} and \eqref{eq:yfp}
into Eq.~\eqref{eq:thetaa} yields
\begin{align}
    \frac{\theta_m}{f_g}
    &=
    \left(
        1-\frac{2M_{mt}}{9}
        -\frac{M_{m\psi}}{a_\psi}
    \right)\frac{f_y}{f_g}
    \nonumber\\
    &\quad
    +\kappa_m
    -\frac{2M_{mt}}{9}\kappa_t
    -\frac{M_{m\psi}}{a_\psi}\kappa_\psi,
\end{align}
where
\begin{equation}
    \kappa_m=\sum_{i\in G}\frac{U_{mi}}{b_i}.
\end{equation}
The conditions $\theta_m<0$, together with
Eq.~\eqref{eq:yuk_existence}, determine the
intervals of $f_y/f_g$ for which this fixed point
is predictive.

Special care is required for the realizations
$R_{1A}$, $R_{1B}$, $R_{2B}$
and $R_{3B}$, in which one of the
chiral components of the heavy quark carries
the same gauge and PQ quantum numbers as the
corresponding SM quark.
At the fixed point $S=\{t,\psi\}$,
the Yukawa stability matrix exhibits a vanishing
eigenvalue.
While a vanishing critical exponent does not
in general determine the relevance of the
corresponding direction, in these cases it can
be identified with a redundant direction in the
Yukawa coupling space, which can be eliminated
by a rotation in the corresponding fermion
field space.
The remaining physical Yukawa directions are
irrelevant within appropriate intervals of
$f_y/f_g$, and these realizations are therefore
retained for the subsequent scalar-sector analysis.

After systematically analyzing the fixed-point
structure of models $R_1$--$R_7$, we find that
all predictive Yukawa fixed points in models
$R_1$--$R_3$ can be represented by $S=\{t,\psi\}$
after eliminating redundant directions.
In contrast, for models $R_4$--$R_7$, predictive
fixed points with either vanishing or non-vanishing
additional Yukawa couplings are found, depending
on the realization, only for $f_y/f_g>0$.

\subsection{Scalar sector}

Following the analysis of Ref.~\cite{Muursepp:2026esk},
we require all three scalar quartic couplings to
be associated with irrelevant directions, selecting
the branch with a negative Higgs quartic and a
positive PQ quartic.

For fixed points at which all additional Yukawa
couplings vanish, the scalar fixed-point structure
is analogous to that of the KSVZ model discussed
in Ref.~\cite{Muursepp:2026esk}, with the appropriate
heavy-quark multiplicity and electroweak gauge
contributions. In particular, we find that the requirements $\lambda_H^\ast < 0$, $\lambda_\phi^\ast > 0$ for irrelevant quartic couplings can only be satisfied on the
branch with a vanishing Higgs portal coupling,
at which the Higgs and PQ quartic fixed-point
equations decouple.

On this branch, a necessary condition for the
existence of a negative irrelevant fixed point
of the Higgs quartic is
\begin{equation}
    \hat C\equiv\frac{1}{(16\pi^2)^2}
    \left(
        \frac{27}{200}g_1^{*4}
        +\frac9{20}g_1^{*2}g_2^{*2}
        +\frac98g_2^{*4}
        -6y_t^{*4}
    \right)>0.
\end{equation}
Substituting the gauge and Yukawa fixed-point
values from Eqs.~\eqref{eq:gfp} and \eqref{eq:yfp}
gives
\begin{equation}\label{eq:window}
    -\kappa_t<
    \frac{f_y}{f_g}<
    -\kappa_t+\sqrt{\frac{27}{8}c_0},
\end{equation}
where
\begin{equation}
    c_0=\frac{27}{200b_1^2}
    +
    \begin{cases}
        \dfrac{9}{20b_1b_2}+\dfrac{9}{8b_2^2},
        & b_2>0,\\[6pt]
        0, & b_2<0.
    \end{cases}
\end{equation}
This interval must overlap with the region of
Yukawa-sector predictivity derived in
Sec.~\ref{sec:yukfp}. The gravitational coefficient $f_\lambda$ is
further constrained by requiring the existence
of a negative irrelevant fixed point for
$\lambda_H$ and the irrelevance of the portal
coupling.

In model $R_3$, the interval in Eq.~\eqref{eq:window}
is incompatible with the existence of the Yukawa
fixed point $S=\{t,\psi\}$.
For models $R_4$--$R_7$, the predictive Yukawa
branches with vanishing additional Yukawa couplings
are similarly incompatible with Eq.~\eqref{eq:window}.

For fixed points with non-vanishing additional
Yukawa couplings, the portal $\beta$-function may
acquire inhomogeneous contributions, requiring
an analysis of the coupled scalar fixed-point
equations. We find that none of these branches
satisfies our scalar-sector requirements.

Combining these results with the gauge-sector
matching conditions of Sec.~\ref{sec:gaugefp},
we retain the viable realizations of models
$R_1$, $R_2$, $R_9$, $R_{10}$, $R_{12}$,
$R_{14}$ and $R_{15}$ for the subsequent RG
matching analysis.

\section{Low-energy matching and axion phenomenology\label{sec:matching}}

\subsection{RG evolution and matching}

We now determine which of the fixed-point branches identified
in Sec.~\ref{sec:fp} can reproduce the measured SM couplings.
Using the next-to-next-to-leading-order (NNLO) matching expressions of
Ref.~\cite{Buttazzo:2013uya} and the experimental input
values of Ref.~\cite{ParticleDataGroup:2024cfk},
we adopt the following $\overline{\rm MS}$ values
at $\mu=m_t$:
\begin{equation}
    (g_1,g_2,g_3)=(0.4627,0.6476,1.1652),
    \qquad y_t=0.9329,\qquad \lambda_H=0.1262.
\end{equation}
The RG evolution is performed with the SM $\beta$-functions
below the heavy quark threshold and with the full
matter content above it, including gravitational corrections
above the Planck scale.
We adopt a common-threshold approximation in which
the heavy quark and the radial PQ scalar are integrated
out at $\mu=M_Q$. The tree-level matching conditions read
\begin{equation}
    M_Q=y_\psi(M_Q)v_a,\qquad
    \lambda_H^{\rm SM}(M_Q)
    =\lambda_H(M_Q)
    -\frac{\lambda_{H\phi}^2(M_Q)}{4\lambda_\phi(M_Q)}.
    \label{eq:pq_threshold}
\end{equation}
At one loop, the gravitational coefficients $f_g$, $f_y$
and $f_\lambda$ are determined sequentially by matching
the interacting gauge coupling(s), the top Yukawa
and the Higgs quartic to their measured low-energy values.
The RG trajectories are obtained by backward integration
from the vicinity of the UV fixed point, with the relevant
gauge directions fixed by their measured low-energy values.
As discussed in Sec.~\ref{sec:gaugefp}, a single interacting
gauge coupling leaves $M_Q$ as a free parameter, whereas
two interacting gauge couplings can determine both
$f_g$ and $M_Q$.

To assess the impact of higher-order corrections,
we numerically continue the one-loop solutions by
interpolating between the one- and two-loop matter
$\beta$-functions,
\begin{equation}
    \beta^{\rm matter}
    =\beta^{(1)}+\epsilon\beta^{(2)},
    \qquad 0\leq\epsilon\leq1,
\end{equation}
while retaining the same parametrization of the gravitational
contributions. At each step, the fixed-point values and the
gravitational coefficients are recalculated by numerically
solving the coupled matching conditions, requiring that
the fixed points remain associated with irrelevant trajectories.
This procedure allows us to assess the persistence of
the one-loop solutions upon the inclusion of two-loop corrections.

\subsection{Viable models and predicted PQ-sector parameters}

The results of the fixed-point analysis and subsequent
RG matching for all fifteen representations are
summarized in Table~\ref{tab:model_summary}. Among the representations satisfying both the gauge
matching and scalar sector predictivity requirements,
the branches of $R_1$ fail to reproduce the measured
Higgs quartic, whereas in models $R_2$ and $R_{14}$
the value of $f_y/f_g$ required to reproduce the top
Yukawa lies outside the interval supporting a predictive
negative Higgs-quartic fixed point.
Consequently, matched solutions at one loop are found
only for models $R_9$, $R_{10}$, $R_{12}$ and $R_{15}$,
with the latter corresponding to an isolated solution
at $M_Q\simeq10^{10.67}$~GeV.

\begin{table}[t]
    \centering
    \renewcommand{\arraystretch}{1.2}
    \setlength{\tabcolsep}{6pt}
    \small
    \begin{tabular}{@{}lccccl@{}}
        \toprule
        Model
        & \shortstack{Gauge\\matching}
        & \shortstack{Predictive\\$\lambda_H^*<0$}
        & \shortstack{One-loop\\matching}
        & \shortstack{Two-loop\\matching}
        & Obstruction \\
        \midrule
        $R_1$
        & $\checkmark$ & $\checkmark$ & $\times$ & ---
        & Higgs quartic matching \\

        $R_2$
        & $\checkmark$ & $\checkmark$ & $\times$ & ---
        & Top Yukawa matching \\

        $R_3$
        & $\checkmark$ & $\times$ & --- & ---
        & Scalar-sector predictivity \\

        $R_4$
        & $\checkmark$ & $\times$ & --- & ---
        & Scalar-sector predictivity \\

        $R_5$
        & $\checkmark$ & $\times$ & --- & ---
        & Scalar-sector predictivity \\

        $R_6$
        & $\checkmark$ & $\times$ & --- & ---
        & Scalar-sector predictivity \\

        $R_7$
        & $\checkmark$ & $\times$ & --- & ---
        & Scalar-sector predictivity \\

        $R_8$
        & $\times$ & $\checkmark$ & --- & ---
        & Gauge matching \\

        $R_9$
        & $\checkmark$ & $\checkmark$
        & $\checkmark$ & $\checkmark$
        & --- \\

        $R_{10}$
        & $\checkmark$ & $\checkmark$
        & $\checkmark$ & $\checkmark$
        & --- \\

        $R_{11}$
        & $\times$ & $\checkmark$ & --- & ---
        & Gauge matching \\

        $R_{12}$
        & $\checkmark$ & $\checkmark$
        & $\checkmark$ & $\checkmark$
        & --- \\

        $R_{13}$
        & $\times$ & $\checkmark$ & --- & ---
        & Gauge matching \\

        $R_{14}$
        & $\checkmark$ & $\checkmark$ & $\times$ & ---
        & Top Yukawa matching \\

        $R_{15}$
        & $\checkmark$ & $\checkmark$
        & $\checkmark$ & $\times$
        & Two-loop continuation \\
        \bottomrule
    \end{tabular}
    \caption{Summary of the fixed-point and RG matching
    analysis for the fifteen preferred hadronic axion
    representations.
    The second and third columns indicate whether the
    one-loop gauge matching and the existence of a
    predictive scalar sector with $\lambda_H^*<0$
    can be satisfied independently.
    For representations with several PQ charge
    assignments, a check mark indicates that the
    corresponding condition is satisfied in at least
    one of the considered realizations.
    A cross denotes an unsuccessful condition or matching,
    while a dash indicates that the subsequent analysis
    was not pursued.
    The two-loop entry for $R_{15}$ denotes the loss
    of the identified one-loop solution under continuation,
    rather than the exclusion of disconnected two-loop
    solutions.}
    \label{tab:model_summary}
\end{table}

\begin{figure}[t]
    \centering
    \includegraphics[width=\textwidth]
    {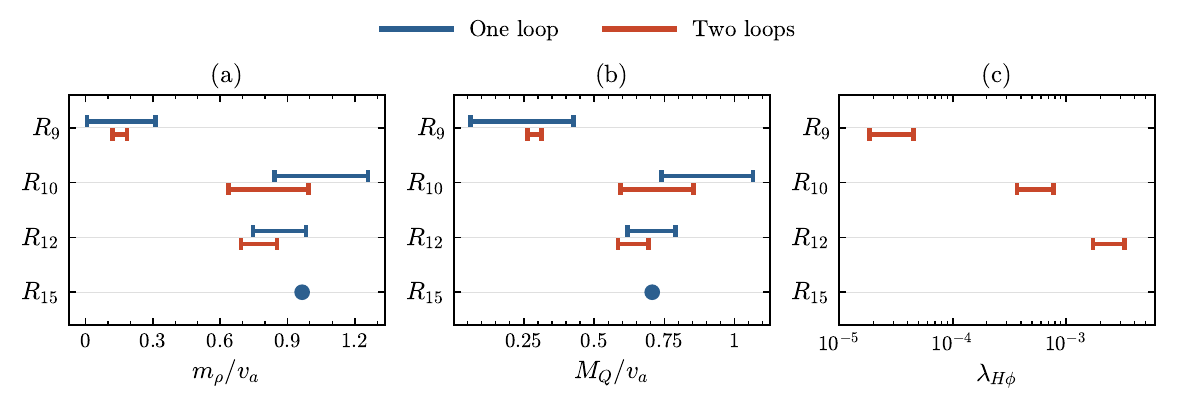}
    \caption{Ranges of (a) the radial-mode mass
    and (b) the heavy-quark mass normalized to the
    PQ breaking scale, and (c) the Higgs portal
    coupling, evaluated at the common matching scale.
    Blue and orange denote the one- and two-loop results,
    respectively. Isolated values are marked by circles.
    The one-loop portal coupling vanishes and is therefore
    not shown in panel (c). $R_{15}$ has no two-loop result, which is why we show only the one-loop solution.
    All ranges refer to the numerically identified
    solutions before imposing phenomenological constraints from axion searches.}
    \label{fig:pq_predictions}
\end{figure}

For these representations, the PQ-sector
couplings and particle masses are determined as
functions of the single remaining free parameter,
$v_a$.
The resulting mass spectrum can conveniently be
characterized by the dimensionless ratios
\begin{equation}
    \frac{M_Q}{v_a}=y_\psi(M_Q),
    \qquad
    \frac{m_\rho}{v_a}
    =\sqrt{2\lambda_\phi(M_Q)},
\end{equation}
evaluated at tree level in the common-threshold
approximation.
The predicted ranges of these ratios, as well as the Higgs portal coupling, are shown in
Fig.~\ref{fig:pq_predictions}.

We observe that model $R_9$ features a substantially lighter
PQ-sector spectrum relative to the symmetry-breaking
scale than models $R_{10}$ and $R_{12}$.
While the portal coupling vanishes at one loop,
the two-loop matter contributions generate a small
positive value, yielding a threshold correction to
the Higgs quartic in Eq.~\eqref{eq:pq_threshold} with $\frac{\lambda_{H\phi}^2(M_Q)}{4\lambda_\phi(M_Q)} \lesssim 10^{-5}$.

For $R_{10}$ and $R_{12}$, the lower bounds on $M_Q$ for
the one-loop solutions are determined by the requirement
that the Higgs quartic at the Planck scale be negative,
whereas the upper bounds occur when its magnitude
reaches the largest value attainable along the
irrelevant trajectories.
For $R_9$, the lower bound is instead associated
with $y_\psi^{*2}\to0$, beyond which the interacting
heavy-quark Yukawa fixed point ceases to exist.

Upon including the two-loop matter contributions,
the solution for $R_{15}$ cannot be continued beyond
$\epsilon\simeq0.21$, while the branches of $R_9$,
$R_{10}$ and $R_{12}$ extend to $\epsilon=1$ over
finite ranges of $M_Q$.
For $R_{10}$ and $R_{12}$, the lower boundaries
correspond to approximate numerical endpoints reached
at large negative values of $f_\lambda/f_g$, whereas the
upper limits are reached when the largest critical
exponent in the scalar sector approaches zero,
signaling the loss of full scalar sector predictivity.

The substantial shifts in the matched parameter
ranges upon including the two-loop contributions
indicate a significant sensitivity to higher-order
corrections.
Furthermore, since our continuation procedure starts
from the identified one-loop solutions, it cannot
exclude disconnected branches emerging at two loops.
We leave a systematic investigation of such solutions
for future work and restrict the following analysis
to models $R_9$, $R_{10}$ and $R_{12}$.

\begin{figure}[t]
    \centering
    \includegraphics[width=\textwidth]
    {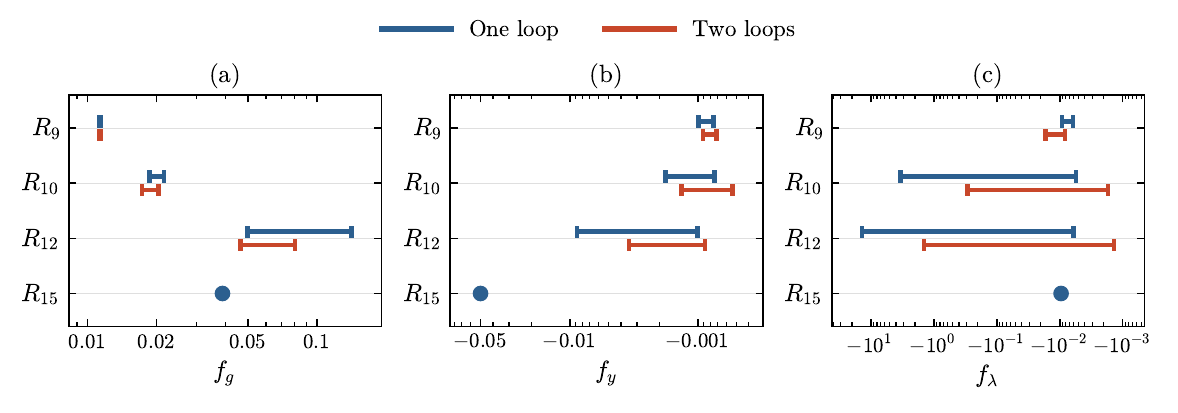}
    \caption{Gravitational coefficients required
    by the RG matching at one and two loops, before
    imposing phenomenological constraints.
    The bars span the minimum and maximum values of $f_g$,
    $f_y$ and $f_\lambda$ over the numerically identified
    matching solutions, with the circles denoting the unique solution for $R_{15}$.}
    \label{fig:gravity_predictions}
\end{figure}

In addition to determining the PQ-sector parameters,
the RG matching constrains the gravitational
coefficients $f_g$, $f_y$ and $f_\lambda$.
The corresponding ranges, presented in
Fig.~\ref{fig:gravity_predictions}, quantify the
gravitational contributions required by each
representation to reproduce the measured SM couplings.
They thus provide a complementary consistency test
of the identified solutions against independent
calculations of the gravitational corrections to the
matter $\beta$-functions within the same parametrization.

\subsection{Phenomenological implications\label{sec:pheno}}

One of the main phenomenological implications of the
predictive fixed points identified in this work is the
restriction of the preferred axion window.
While in conventional hadronic axion models the PQ
symmetry-breaking scale remains a free parameter,
the requirement of matching the UV fixed-point solutions
to the measured SM couplings restricts its allowed range.
Combined with the model-dependent electromagnetic and
color anomaly coefficients, this yields distinct
predictions for the axion mass and photon coupling.

\begin{figure}[t]
    \centering
    \includegraphics[width=\textwidth]{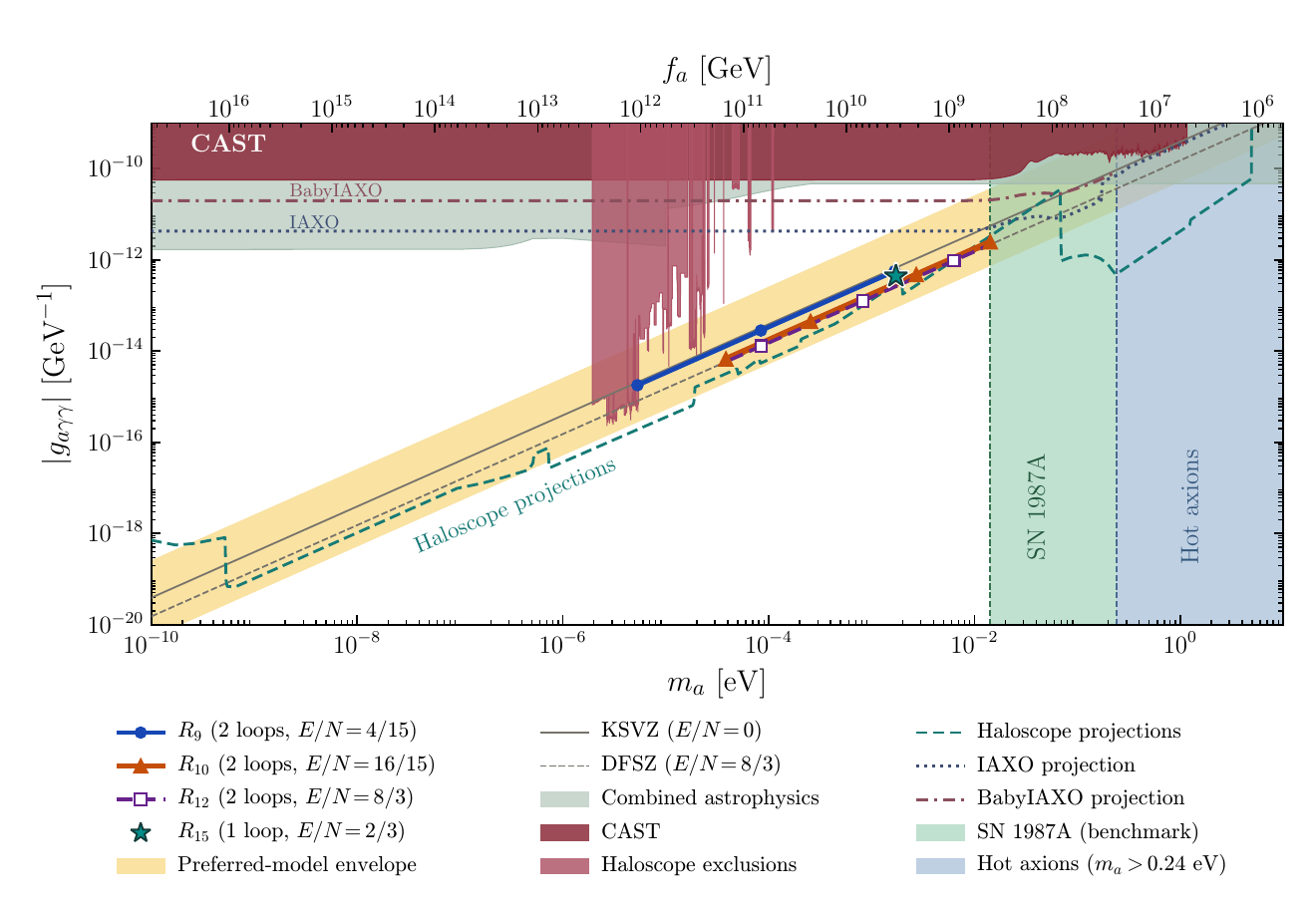}
    \caption{Predicted axion mass and photon coupling
    for the two-loop solutions of $R_9$, $R_{10}$ and
    $R_{12}$, and the isolated one-loop solution of
    $R_{15}$. The yellow region denotes the envelope of
    the fifteen preferred axion models of
    Ref.~\cite{DiLuzio:2017pfr}.
    The model predictions use the central value of the
    QCD contribution to the photon coupling.
    Experimental exclusions and sensitivities are taken
    from Ref.~\cite{OHare:AxionLimits}; haloscope limits
    assume the local axion DM density adopted
    in the respective analyses.
    The upper axis gives the physical decay constant
    $f_a$. The vertical green and blue regions indicate
    the benchmark QCD-axion constraints from SN~1987A
    ($f_a\gtrsim4\times10^8$~GeV)~\cite{Carenza:2019pxu}
    and hot DM ($m_a\lesssim0.24$~eV)
    ~\cite{Notari:2022ffe}, respectively.
    These rely on the assumed axion-nucleon couplings
    and cosmological history. No cold axion abundance
    constraint is imposed.}
    \label{fig:window}
\end{figure}

Using $f_a=v_a/N_{\rm DW}$, the predicted PQ scales
translate through Eq.~\eqref{eq:gagg} into the line
segments in the $(m_a,|g_{a\gamma\gamma}|)$ plane
shown in Fig.~\ref{fig:window}.
The enlarged axion window of
Refs.~\cite{DiLuzio:2016sbl,DiLuzio:2017pfr},
represented by the yellow band, encompasses the
predictions of the fifteen preferred hadronic axion
models.
The requirement of predictive dimensionless couplings
compatible with the measured SM couplings reduces this
window to only three model lines at two-loop order.
Whereas the PQ breaking scale remains a free
parameter in the conventional analysis, the UV
fixed-point and RG matching conditions restrict each
of these lines to a finite segment, yielding both
lower and upper bounds on the axion mass.

We observe that the $R_9$ model yields the highest axion-photon coupling at a fixed mass, largely overlapping with the $E/N = 0$ benchmark of the KSVZ model. On the other hand, the predictions of $R_{10}$ and $R_{12}$ are largely overlapping, and so cannot be clearly resolved from the plot. The isolated one-loop solution of $R_{15}$ is shown
by the green star for comparison.

Adopting the benchmark astrophysical lower bound
$f_a\gtrsim4\times10^8$~GeV~\cite{Carenza:2019pxu,Raffelt:2006cw} further restricts $R_{10}$
and $R_{12}$ but leaves $R_9$ unaffected.
The resulting axion mass ranges are
\begin{equation}
    m_a\simeq
    \begin{cases}
        5\,\mu{\rm eV}\text{--}1.7\,{\rm meV}, & R_9,\\
        0.04\text{--}14\,{\rm meV}, & R_{10},R_{12}.
    \end{cases}
\end{equation}
The restricted mass ranges provide an additional means
of discriminating between the surviving representations.
In particular, axion masses below approximately
$40\,\mu{\rm eV}$ are realized exclusively in $R_9$,
whereas masses above $1.7\,{\rm meV}$ are accessible
only in $R_{10}$ and $R_{12}$.

Parts of the predicted segments fall within the
projected sensitivity of axion haloscopes, whose
reach depends on the local axion DM density.
In particular, the lowest-mass end of $R_9$ overlaps
with existing haloscope exclusions under the assumption
that axions account for the local DM.

The surviving representations admit dimension-five
transition dipole operators~\cite{DiLuzio:2017pfr},
which, for Planck suppression, give the decay-width
estimate
\begin{equation}
    \Gamma_Q\sim 1.7\times10^{-5}\,{\rm GeV}\,
    |c_5|^2
    \left(\frac{M_Q}{5\times10^{11}\,{\rm GeV}}\right)^3,
    \qquad M_Q=N_{\rm DW}y_\psi f_a,
\end{equation}
where $c_5$ is normalized to the decay estimate of
Ref.~\cite{DiLuzio:2017pfr}.
Over the astrophysically allowed portions of the
identified two-loop solutions, we obtain the
conservative lower estimates
\begin{equation}
    \Gamma_Q\gtrsim |c_5|^2
    \begin{cases}
        1.3\times10^{-11}\,{\rm GeV}, & R_9,\\
        2.2\times10^{-13}\,{\rm GeV}, & R_{10},\\
        3.7\times10^{-13}\,{\rm GeV}, & R_{12}.
    \end{cases}
\end{equation}
Thus $|c_5|\gtrsim2\times10^{-5}$ is sufficient
to satisfy the illustrative requirement of decay
before big-bang nucleosynthesis (BBN),
$\Gamma_Q\gtrsim6.6\times10^{-23}$~GeV,
in all three models.

Unlike the renormalizable couplings, the Wilson
coefficients of the decay operators are not determined
in our truncation. Studies of other dimension-five
operators in asymptotically safe gravity suggest
that their fixed-point values may vanish
\cite{deBrito:2021akp,Assant:2025gto}.
Whether the same occurs for the transition dipole
operators considered here, and whether their
coefficients are associated with relevant or
irrelevant directions, remains to be investigated.

In the absence of heavy-quark decay interactions,
thermally produced heavy quarks would constitute
stable strongly interacting relics.
Despite the possible enhancement of their annihilation
rate after QCD confinement, their large masses would
generically lead to an excessive relic abundance.
Additional constraints arise from searches for
anomalously heavy isotopes and other astrophysical
consequences of stable colored particles~\cite{DiLuzio:2017pfr,Gross:2018zha}.

Furthermore, even heavy quarks decaying before BBN
may induce an intermediate period of matter domination
and subsequent entropy production, modifying the
axion relic abundance
\cite{Cheek:2023fht}.
The cosmological viability of the identified solutions
is therefore conditional on the heavy-quark decay
interactions and the resulting cosmological history.

The surviving representations have $N_{\rm DW}=5$
($R_9$, $R_{10}$) and $N_{\rm DW}=6$ ($R_{12}$).
Consequently, post-inflationary PQ breaking requires
a mechanism for destabilizing the string--domain-wall
network. One possibility is a small explicit
PQ-breaking contribution to the axion potential
\cite{Hiramatsu:2012gg,Ringwald:2015dsf},
\begin{equation}
    \Delta V=-\Lambda_b^4
    \cos\left(p\frac{a}{v_a}+\delta\right).
\end{equation}
Such a contribution may arise from a higher-dimensional
operator proportional to
$c_p\Phi^p/\MPl^{p-4}+\mathrm{h.c.}$, yielding
\begin{equation}
    \Lambda_b^4=
    \frac{2|c_p|}{\MPl^{p-4}}
    \left(\frac{N_{\rm DW}f_a}{\sqrt{2}}\right)^p.
\end{equation}
Here $p>4$ is chosen to be coprime to $N_{\rm DW}$
in order to avoid a residual discrete symmetry
protecting the QCD vacuum degeneracy.
Alternatively, a bias can be generated radiatively by
a small bare mass of the fermion coupled to the
symmetry-breaking scalar~\cite{Atta:2026pvw}.
The resulting energy splitting between the vacua,
$\Delta V_{\rm bias}$, drives the network toward
annihilation when the bias pressure becomes comparable
to the curvature pressure of the walls,
$H_{\rm ann}\sim\Delta V_{\rm bias}/\sigma_{\rm DW}$,
where $\sigma_{\rm DW}\simeq8m_a(T)f_a^2$.

Assuming radiation domination and annihilation below
the temperature at which the domain-wall tension
approaches its zero-temperature value, requiring
annihilation before wall domination and BBN gives,
up to numerical factors associated with the network
dynamics~\cite{Saikawa:2017hiv},
\begin{equation}
    \Delta V_{\rm bias}\gtrsim
    \max\left[
        \frac{\sigma_{\rm DW}^2}{\MPl^2},
        \ \sigma_{\rm DW}H_{\rm BBN}
    \right],
\end{equation}
where $\MPl$ is the reduced Planck mass.
On the other hand, preserving the PQ solution to the
strong CP problem requires the induced vacuum angle
to satisfy $|\bar\theta|\lesssim10^{-10}$.
For a small bias,
\begin{equation}
    |\bar\theta|\simeq
    \frac{p}{N_{\rm DW}}
    \frac{\Lambda_b^4}{\chi(0)}
    |\sin\delta_{\rm vac}|,
\end{equation}
where $\chi(0)$ is the zero-temperature QCD topological
susceptibility and $\delta_{\rm vac}$ is the bias phase
at the selected QCD minimum.
Since the domain-wall tension and PQ breaking scale
are restricted by the RG matching conditions,
these competing requirements translate into constraints
on the Wilson coefficients and phases of explicit
PQ-breaking operators.
Planck suppression alone does not necessarily ensure
compatibility with the axion quality requirement,
particularly for operators of relatively low dimension.
Although a suitably aligned bias can suppress the
induced vacuum angle, neither its magnitude nor its
alignment is predicted within our truncation.

The subsequent domain wall annihilation produces both non-thermal
axions and gravitational waves.
At fixed wall tension, later annihilation generally
enhances the abundance of both components while
lowering the characteristic gravitational wave
frequency during radiation domination.
The requirement that the axions produced by the
annihilating network do not overclose the Universe
therefore imposes an additional lower bound on
the bias, consequently constraining the gravitational wave
signal~\cite{Hiramatsu:2012gg,Kawasaki:2014sqa,
Kadota:2015dza},
which may be modified by an intermediate
period of heavy-quark domination and subsequent
entropy production~\cite{Harigaya:2018ooc}.
Without specifying the explicit PQ-breaking
interactions (for possible realizations, see Ref.~\cite{Zantedeschi:2026iql}) and the cosmological history, neither
the total axion abundance nor the resulting
gravitational wave spectrum is predicted by the
present analysis.
The window in Fig.~\ref{fig:window} is therefore
conditional on successful domain-wall annihilation
and a viable relic abundance.

The restricted axion mass ranges may also have
implications for the formation of axion miniclusters.
In the conventional radiation-dominated post-inflationary
scenario with prompt domain-wall annihilation and a fixed
axion relic abundance, the characteristic minicluster
mass scales approximately as
$M_0\propto m_a^{-1/2}$~\cite{Ellis:2020gtq}.
The lower and upper bounds on the axion mass would
therefore translate into upper and lower bounds on
this characteristic mass scale.
However, for the surviving representations with
$N_{\rm DW}>1$, late domain-wall annihilation may
seed density perturbations on larger scales
\cite{Ellis:2022grh}.
A quantitative prediction of the minicluster population
thus requires specifying the domain-wall annihilation
mechanism and the cosmological history.

The restricted PQ-sector parameter space also
constrains the properties of topological defects.
Before the QCD axion potential becomes relevant,
the global string tension in the leading-logarithmic
approximation is~\cite{Gorghetto:2018myk}
\begin{equation}
    \mu_{\rm str}\simeq
    \pi N_{\rm DW}^2 f_a^2
    \ln\left(\frac{m_\rho}{H}\right),
\end{equation}
where both $f_a$ and $m_\rho$ are restricted by the
RG matching conditions.
Within the cosine approximation adopted above,
the zero-temperature domain-wall tension can be
expressed using Eq.~\eqref{eq:gagg} as
\cite{GrillidiCortona:2015jxo}
\begin{equation}
    \sigma_{\rm DW}(0)\simeq 8m_a f_a^2
    \simeq 2.6\times10^8\,\gev^3
    \left(\frac{1\,{\rm meV}}{m_a}\right).
\end{equation}
The predicted axion mass ranges then translate into
\begin{equation}
    \sigma_{\rm DW}(0)\simeq
    \begin{cases}
        (1.5\times10^8\text{--}5.2\times10^{10})\,\gev^3,
        & R_9,\\
        (1.9\times10^7\text{--}6.5\times10^9)\,\gev^3,
        & R_{10},R_{12}.
    \end{cases}
\end{equation}
These restrictions reduce the parameter space
governing the production of non-thermal axions
and gravitational waves from topological defects
\cite{Hiramatsu:2012gg,Saikawa:2017hiv}.

\section{Conclusions}\label{sec:summary}

We have investigated whether asymptotic safety,
within a heuristic multiplicative parametrization
of gravitational corrections, can single out
viable hadronic axion models.
For each of the fifteen preferred heavy-quark
representations, we classified the one-loop
UV fixed points of the gauge, Yukawa and
scalar sectors, including, where allowed, additional
renormalizable Yukawa interactions between the
heavy quark and SM quarks.
The requirement of predictive Yukawa and scalar
sectors, together with a negative Higgs-quartic
fixed point, significantly restricts the available
fixed-point solutions.

Requiring these solutions to reproduce the measured
SM couplings selects four representations at one
loop: $R_9$, $R_{10}$, $R_{12}$ and $R_{15}$.
While $R_{15}$ admits an isolated solution, the
other three retain the PQ symmetry-breaking scale
as a single free parameter, which uniquely fixes the
remaining PQ-sector parameters.
Only three of these, $R_9$, $R_{10}$ and $R_{12}$, could be continued to the full two-loop matter system.
Matching the predictions to the measurements at low energies also restricts the gravitational
coefficients $f_g$, $f_y$ and $f_\lambda$, providing
a complementary method for testing these models against
independent calculations of the gravitational
contributions to the matter $\beta$-functions.

The main phenomenological consequence is a substantial
reduction of the preferred axion window in the axion mass--photon coupling plane.
Instead of the broad band spanned by the fifteen
preferred hadronic axion models, the identified
two-loop solutions select three finite line segments
in the axion mass--photon coupling plane, yielding
both lower and upper bounds on the axion mass.
After imposing the benchmark astrophysical constraint,
the predicted mass ranges are
$m_a\simeq5\,\mu{\rm eV}$--$1.7\,{\rm meV}$
for $R_9$ and $0.04$--$14\,{\rm meV}$ for
$R_{10}$ and $R_{12}$.
Among the identified solutions, masses below
approximately $40\,\mu{\rm eV}$ are therefore
exclusive to $R_9$, whereas masses above
$1.7\,{\rm meV}$ require $R_{10}$ or $R_{12}$.
Parts of the predicted segments are accessible to
axion haloscope searches, depending on the local
axion DM abundance.

The restricted PQ-sector parameter space also
constrains the properties of the heavy quarks and
topological defects in the post-inflationary scenario.
Since all three surviving representations have
$N_{\rm DW}>1$, the cosmological viability of these
models requires successful domain-wall annihilation
and sufficiently rapid heavy-quark decays, or a
mechanism suppressing the heavy-quark abundance.
A determination of the axion relic abundance and
the associated gravitational wave and minicluster
phenomenology requires further input beyond the
present truncation.

Finally, the predictivity of the dimensionless couplings
does not resolve the electroweak hierarchy problem.
The dimensionful scalar mass parameters remain free,
while the predicted heavy-quark Yukawa and scalar portal
couplings imply large contributions to the Higgs mass
parameter at the PQ threshold, necessitating fine-tuning
to reproduce the observed electroweak scale.

Our results rely on the heuristic parametrization
of gravitational corrections, their sharp decoupling
at the Planck scale and the assumed universality
of the gravitational coefficients within each
coupling sector.
The significant shifts between the one- and two-loop
results motivate an investigation of higher-order
corrections, while disconnected solution branches
appearing only at two loops cannot be excluded by
our continuation procedure.
Possible avenues for future investigations include the analysis of additional
Yukawa fixed points, more general heavy-quark sectors
and the higher-dimensional operators responsible
for heavy-quark decays and explicit PQ breaking.

In conclusion, we have highlighted three complementary aspects of
the interplay between axion physics and asymptotically
safe gravity.
First, the requirement of UV predictivity provides
a selection criterion for hadronic axion models in the post-inflationary symmetry breaking scenario,
restricting both the viable representations and
their phenomenological parameter space.
Second, future measurements of axion properties,
in particular of its mass and couplings, could
falsify the specific asymptotically safe scenario
considered in this work.
Finally, the constraints on the gravitational
coefficients $f_g$, $f_y$ and $f_\lambda$ derived
from the RG matching provide consistency conditions
for independent calculations of the gravitational
contributions to the matter $\beta$-functions.
Hadronic axion models thus offer a framework in which
the predictive power of asymptotic safety and its
phenomenological viability can be tested simultaneously.

\section*{Acknowledgments}
This work was supported by the Estonian Research Council grants TARISTU24-TK10, TARISTU24-TK3, and the CoE grant TK202 ``Foundations of the Universe''. KM was supported
by the Estonian Research Council personal grant PUTJD1256.

\bibliographystyle{utphys}
\bibliography{refs}

\end{document}